\documentclass[aps,prl,reprint,amsmath,amssymb,superscriptaddress,longbibliography,floatfix]{revtex4-2}
\usepackage[T1]{fontenc}
\usepackage{lmodern,microtype}
\usepackage{graphicx,booktabs,bm}
\usepackage{xcolor}
\usepackage[colorlinks=true,linkcolor=blue,citecolor=blue,urlcolor=blue]{hyperref}
\usepackage[figure,figure*]{hypcap}

\renewcommand{\arraystretch}{1.2}
\newcommand{\Mc}{\mathcal M}
\newcommand{\gw}{\textsc{GWPT-CUDA}}
\newcommand{\approximant}{\textsc{IMRPhenomXPHM}}

\hypersetup{pdfauthor={},pdftitle={Rapid Gravitational-Wave Inference with Batched Parallel Tempering}}

\newcommand{\costrows}{%
32 & 86.55 & 24.97 & 77.80 & 21.20 & 4.08 & 1.18 \\
128 & 254.63 & 78.27 & 241.20 & 62.99 & 4.04 & 1.24 \\
256 & 418.01 & 126.88 & 392.40 & 102.60 & 4.07 & 1.24 \\
}
\newcommand{\eventrows}{%
GW240426 & 10.3 & 12.5 & 20.5 & 96.16 & 96.61 & 89.19 & 90.30 & 1.0016 & 112.7 ($a_1$) & Pass \\
GW240920 & 37.4 & 14.1 & 23.1 & 94.74 & 95.81 & 87.64 & 89.68 & 1.0053 & 32.7 ($a_2$) & Fail \\
GW241225 & 19.5 & 13.9 & 22.5 & 95.17 & 96.04 & 88.14 & 90.15 & 1.0032 & 76.7 ($a_2$) & Fail \\
GW250114 & 78.6 & 14.2 & 23.3 & 94.19 & 95.08 & 88.68 & 90.22 & 1.0027 & 13.5 ($a_1$) & Fail \\
GW250118 & 13.9 & 14.9 & 23.8 & 95.36 & 96.27 & 88.28 & 90.06 & 1.0041 & 10.2 ($a_1$) & Fail \\
}
\newcommand{\quantilerows}{%
GW240426 & 0.47 & 0.55 & 15 & 15 & 15 \\
GW240920 & 1.35 & 0.68 & 14 & 15 & 14 \\
GW241225 & 0.86 & 1.14 & 15 & 14 & 14 \\
GW250114 & 1.23 & 1.96 & 12 & 11 & 8 \\
GW250118 & 0.48 & 1.48 & 15 & 15 & 15 \\
\midrule
All 75 & 0.78 & 1.12 & 71 & 70 & 66 \\
}
\newcommand{\fourstartrows}{%
GW240426 & 1.0766 & 1.0794 & $q$ & 38.7 & 235.8 & 4/4 \\
GW240920 & 1.2110 & 1.0477 & $q$ & 52.0 & 102.3 & 1/4 \\
GW241225 & 1.3215 & 1.1607 & $\Mc_{\rm det}$ & 16.4 & 36.1 & 1/4 \\
GW250114 & 1.1858 & 1.1276 & $\chi_{\rm eff}$ & 22.8 & 71.0 & 2/4 \\
GW250118 & 1.1353 & 1.1087 & $\cos\theta_{JN}$ & 23.2 & 186.9 & 1/4 \\
}

\makeatletter
\newenvironment{widegridtable}{%
    \par\vspace{0.20\baselineskip}\noindent
    \begin{minipage}{\textwidth}
    \def\@captype{table}\small
    \setlength{\belowcaptionskip}{4pt}
}{%
    \end{minipage}\par\vspace{0.20\baselineskip}
}
\makeatother

\begin{document}
\title{Rapid Gravitational-Wave Inference with Batched Parallel Tempering}
\author{Hengyu Wu}
\affiliation{School of Physics and Optoelectronic Engineering, Yangtze University, Jingzhou 434023, China}

\author{Tonghua Liu}
\email{liutongh@yangtzeu.edu.cn}
\affiliation{School of Physics and Optoelectronic Engineering, Yangtze University, Jingzhou 434023, China}

\author{Cheng-Gang Shao}
\email{cgshao@hust.edu.cn}
\affiliation{School of Physics and Optoelectronic Engineering, Yangtze University, Jingzhou 434023, China}

\author{Shuo Cao}
\email{caoshuo@bnu.edu.cn}
\affiliation{Frontier Science Institute of Astronomy and Astrophysics, Beijing Normal University, Beijing 100875, People’s Republic of China;}
\affiliation{Department of Astronomy, Beijing Normal University, Beijing 100875, People’s Republic of China}

\author{Bing Sun}
\email{bingsun@bua.edu.cn}
\affiliation{Department of Basic Courses, Beijing University of Agriculture, Beijing 102206, China}

\author{Marek Biesiada}
\affiliation{National Centre for Nuclear Research, Pasteura 7, PL-02-093 Warsaw, Poland}

\author{Kai Liao}
\email{liaokai@whu.edu.cn}
\affiliation{School of Physics, Wuhan University, Wuhan 430072, China}
\begin{abstract}
Updates to waveform models or detector calibration can shift the inferred masses and spins of merging black holes. Distinguishing such shifts from Monte Carlo fluctuations requires repeated analyses that can take hours each. Using a multicore processor and a single consumer-grade graphics processing unit (GPU), we reanalyzed five binary black hole mergers in under two hours. These include the two loudest of the 161 new candidates in the Gravitational-Wave Transient Catalog (GWTC-5.0). Gravitational-Wave Parallel Tempering with CUDA (GWPT-CUDA) batches likelihood evaluations across temperatures and jointly samples source and calibration parameters. The processor generates waveforms in parallel, while native CUDA kernels evaluate the network likelihood over the full analysis frequency grid. For 15 source parameters per event, we normalize absolute differences from catalog values by the corresponding 90\% credible interval width in the catalog. The median normalized differences are 0.78\% for posterior medians and 1.12\% for interval widths.
\end{abstract}
\maketitle
\raggedbottom
\clubpenalty=10000
\widowpenalty=10000
\displaywidowpenalty=10000

\textit{Introduction.---}
Testing whether a peak in the black hole mass spectrum persists across waveform models requires reanalyzing the same mergers. Islam \textit{et al.}~\cite{2025PhRvD.112d4001I} found appreciable shifts in source parameters for over 20\% of 47 binary black hole (BBH) mergers reanalyzed with a numerical relativity surrogate. Reanalysis after waveform or calibration updates~\cite{2025PhRvD.112h4004F,2026arXiv260527224T} becomes costlier as catalogs grow. The Gravitational-Wave Transient Catalog (GWTC-5.0) lists 390 compact binary merger candidates and uses at least three waveform models for detailed BBH analyses~\cite{2026arXiv260527225T}. Stochastic sampling can take hours to days per event~\cite{2021PhRvL.127x1103D,2026arXiv261206190N}, with additional costs for each waveform model~\cite{2026ApJ..1004L..22A}. Repeated inference could also show how waveform choice affects tests of polarization birefringence using GW231123~\cite{2026arXiv260516425L} and how sky-location priors from galaxy catalogs help determine whether two signals are lensed images of the same merger~\cite{2026PhRvD.113h3009L}. Rapid inference also aids alert follow-up~\cite{2024PNAS..12116474C}. For a third-generation network comprising the Einstein Telescope and two Cosmic Explorer detectors~\cite{2020JCAP...03..050M}, Hu and Veitch~\cite{2025PhRvD.112h4039H} estimate 1.7 million processor core-hours per month for standard BBH inference alone. An independent simulation at median merger rates predicts about 480,000 detections per year, including 86,000 BBH mergers~\cite{2021PhRvD.104d4003S}. Fitting three waveform models separately to each of these BBH signals would require about 260,000 single-event analyses.

Repeated likelihood evaluations drive much of this cost~\cite{2015PhRvD..91d2003V,2019ApJS..241...27A}. Reduced-order quadrature~\cite{2015PhRvL.114g1104C}, relative binning~\cite{2018arXiv180608792Z,2021PhRvD.104l3030L}, and multibanding~\cite{2021PhRvD.104d4062M} accelerate these evaluations. Neural posterior estimators can amortize training costs across events, enabling rapid inference for data drawn from the training distribution~\cite{2021PhRvL.127x1103D}. Normalizing flows can fit individual-event posteriors~\cite{2020PhRvD.102j4057G}, provide proposals for importance sampling with the target likelihood and prior~\cite{2023PhRvL.130q1403D}, and support inference from pulsar timing array data~\cite{2025PhRvL.135g1401V}. Graphics processing units (GPUs) accelerate likelihood evaluation, extrinsic-parameter marginalization, and nested sampling~\cite{2019PhRvD.100d3030T,2019PhRvD..99h4026W,2026RASTI...5ag034P,2026arXiv260728265Y}. Ng \textit{et al.}~\cite[Table~II]{2026arXiv261206190N} reported higher throughput with a JAX-based parallel nested sampler on one GPU than with their \textsc{Bilby}--\textsc{dynesty} baseline on central processing unit (CPU) cores~\cite{2020MNRAS.493.3132S}. GPU-based parallel tempering has enabled global fits to simulated space-based data~\cite{2025PhRvD.111b4060K}.

\begin{figure}[t]
\centering
\vspace{3.3pt}
\setlength{\abovecaptionskip}{0pt}
\includegraphics[width=\columnwidth,trim=0 5bp 0 3bp,clip]{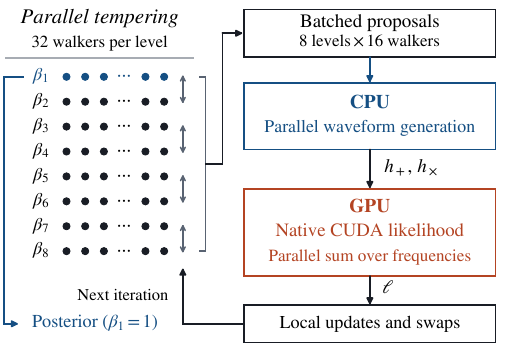}
\caption{Parallel tempering and CPU--GPU likelihood evaluation in \gw{}. Each of the eight levels has 32 walkers; in each differential-evolution half step, 16 propose new states, giving 128 candidates. The diagram follows the path for new waveforms. A multicore CPU generates both polarizations; the GPU evaluates the detector-network likelihood. Each level accepts or rejects its own candidates; adjacent levels attempt swaps after each iteration. Posterior samples come from the cold level at inverse temperature one.}
\label{fig:design}
\vspace{-19.4505pt}
\end{figure}

We sample the posterior directly. To test a revised waveform or calibration model, we update the likelihood and rerun the same sampler without training a neural posterior estimator. We use the temperature ladder of parallel tempering~\cite{1996JPSJ...65.1604H,2016MNRAS.455.1919V,2021MNRAS.507.2037A} both to explore the posterior and to batch proposals across temperatures at each half step (Fig.~\ref{fig:design}). A multicore CPU generates waveforms in parallel. A native kernel for NVIDIA's Compute Unified Device Architecture (CUDA) evaluates the temperature-independent log likelihood ratio $\ell$ for each proposal over the full analysis frequency grid. Each level uses its own inverse temperature in the acceptance test. We apply Gravitational-Wave Parallel Tempering with CUDA (GWPT-CUDA) to five BBH mergers from GWTC-5.0~\cite{2026arXiv260527225T}. Their network signal-to-noise ratios range from the median to the maximum among the 161 new candidates (Table~\ref{tab:runs} in the Supplemental Material~\footnote{See \hyperref[sec:supplement]{Supplemental Material} at [URL will be inserted by publisher] for sampling details, timing measurements, posterior comparisons, and convergence diagnostics.}). We use the same grid and sampling budget for all five events and repeat each analysis from independent starts.

\textit{Parallel tempering.---}
Let $d$ be strain data, $\theta$ the vector of source and calibration parameters, and $\pi(\theta)$ the prior probability density. At inverse temperature $\beta_i$, the target distribution that we sample takes the form
\begin{equation}
p_{\beta_i}(\theta|d)\propto\pi(\theta)\exp[\beta_i\ell(\theta)] ,
\label{eq:post}
\end{equation}
where $\ell$ is the log likelihood ratio comparing the signal-plus-noise hypothesis with the noise-only hypothesis. Only the likelihood term is weighted by the inverse temperature; the prior is unchanged. At $\beta_1=1$ the target is the posterior; at $\beta_i<1$ the downweighted likelihood helps walkers move among modes. In a simulated strongly lensed gravitational-wave beat signal, for example, the posterior for the relative time delay between lensed images may have multiple peaks~\cite{2026A&A...714A.436W}.

At level $i$, the likelihood contributes $\beta_i[\ell(\theta')-\ell(\theta)]$ to the log acceptance ratio of a move $\theta\to\theta'$. Prior and proposal-density ratios may enter the full Metropolis--Hastings ratio~\cite{1970Bimka..57...97H}. Each level has two groups of 16 walkers. In each half step, differential evolution uses differences between states in one group to propose moves for the other. The groups then exchange roles. When all 128 candidates require new waveforms, we assign two candidates per CPU task. Processing one level at a time supplies only eight tasks for 24 workers. Batching proposals across all eight levels supplies 64 tasks at once and lets the GPU evaluate all 128 candidates in one call.

After each iteration, we pair walkers across neighboring levels $i$ and $j$ and propose a temperature exchange, accepted with probability
\begin{equation}
 P_{\rm swap}=\min\{1,\exp[(\beta_i-\beta_j)(\ell_j-\ell_i)]\},
 \label{eq:swap}
\end{equation}
where $\ell_i,\ell_j$ are the log likelihood ratios of the paired walkers. Adjacent pairs alternate between $(1,2),(3,4),\ldots$ and $(2,3),(4,5),\ldots$ in successive iterations. When a swap is accepted, the two walkers exchange states together with their cached quantities.

\textit{CPU--GPU likelihood evaluation.---}
The CPU generates new waveforms as needed by calling \textsc{LALSimulation}~\cite{LALSuite2018} for $h_+$ and $h_\times$. The GPU computes detector responses and inner products. We reuse both polarizations whenever they remain unchanged at the reference distance. Updates to inclination or coalescence phase can require new waveforms. Changes in sky position, arrival time, or polarization angle at fixed polarizations require only a new projection and inner products. For changes in distance alone, we reuse the stored inner products. At reference luminosity distance $D_0$, the strain in detector $k$ is
\begin{equation}
h_{k0}(f)=C_k(f)e^{-2\pi if\tau_k}
\sum_{P=+,\times} F_k^P h_P(f),
\label{eq:signal}
\end{equation}
where $F_k^P$ are the antenna responses, $\tau_k$ the arrival time relative to the start of the data segment, and $C_k$ the complex calibration factor~\cite{2012PhRvD..85f4034V}. We sample the arrival time at the Livingston detector (L1) relative to the trigger. The sky position then determines the time shifts to the geocenter and the other detectors. With all other parameters fixed, the luminosity distance $D_L$ rescales the strain as $h_k=u h_{k0}$ with $u=D_0/D_L$. For stationary Gaussian noise uncorrelated between detectors, we obtain~\cite{1994PhRvD..49.2658C,2020CQGra..37e5002A}
\begin{align}
\ell &= uA-\tfrac12 u^2B,\label{eq:coeff}\\
A &= \sum_k(d_k|h_{k0})_k,\quad
B = \sum_k(h_{k0}|h_{k0})_k,\nonumber
\end{align}
with $(a|b)_k=4\Delta f\,\mathrm{Re}\sum_f a^*(f)b(f)/S_k(f)$ summed over all frequency bins in the band; $S_k$ is the one-sided noise power spectral density and $\Delta f$ the frequency spacing.

The GPU evaluates $A$ and $B$ in parallel over frequency. One CUDA thread block per projection sums the contributions from both detectors. Threads apply the antenna responses, time shifts, and calibration to disjoint frequency bins without writing the projected strain to global memory. Updates to detector response or calibration reuse both polarizations~\cite{2015PhRvD..92b3002P,2024PhRvD.110d4010R,2021MNRAS.507.2037A}. The inverse-distance scaling in Eq.~(\ref{eq:coeff}) permits explicit sampling of $D_L$. For a Gaussian proposal in the transformed distance variable~\cite{Cotter2013STS}, the stored inner products $A$ and $B$ determine the log likelihood ratio at the proposed distance (Supplemental Material, Sec.~\ref{sec:distance}).

\textit{Event analysis.---}
The five GWTC-5.0 mergers~\cite{2026arXiv260527225T} span network matched-filter signal-to-noise ratios (SNRs) from 10.3 to 78.6 (Table~\ref{tab:runs}). We use 8 s of Hanford and Livingston strain from the Laser Interferometer Gravitational-Wave Observatory~\cite{2015CQGra..32g4001L}. For each event we use all 3425 frequency bins from 20 to 448 Hz. We model the signals with \approximant{} (SpinTaylor precession and higher multipoles)~\cite{2021PhRvD.103j4056P,2020PhRvD.102f4002G,2025PhRvD.111j4019C} and generate all waveforms on the CPU. We jointly sample 15 source parameters and 40 spline calibration coefficients~\cite{2026arXiv260527224T}. Initial states come from independent searches within the prior bounds. At each iteration, we propose updates to the waveform parameters, detector-response parameters, calibration coefficients, and luminosity distance in turn. Every 32 iterations, we also propose a joint move. Of the 10.32 million proposals per event, excluding exchanges, 2.64 million require waveform generation and 74.4\% reuse cached waveforms.

\begin{table}[t]
\caption{Relative throughput and cumulative wall time. Upper: for 128 fixed proposals, we normalize throughput to the rate for one temperature level per batch; values are medians across the four events with paired timing records (excluding GW240920), with ranges in parentheses. Lower: cumulative wall times include initialization and warmup for each of the five events; times are interpolated at 5,000 iterations and measured at 10,000 iterations.}
\label{tab:time}\vspace{3.3695pt}
\centering
\small
\setlength{\tabcolsep}{2pt}
\renewcommand{\arraystretch}{1.16}
\begin{tabular*}{\columnwidth}{@{\extracolsep{\fill}}ccc@{}}
\toprule
& \multicolumn{2}{c@{}}{Relative throughput} \\
\cmidrule(lr){2-3}
\raisebox{0.85em}[0pt][0pt]{Levels per batch} & Waveform generation & Waveform reuse \\
\midrule
1 & 1.00 & 1.00 \\
2 & 1.40 (1.37--1.46) & 1.99 (1.99--2.00) \\
4 & 1.95 (1.89--2.02) & 3.22 (3.21--3.27) \\
8 & 2.40 (2.29--2.54) & 5.37 (5.35--5.37) \\
\midrule
& \multicolumn{2}{c@{}}{Cumulative wall time (min)} \\
\cmidrule(lr){2-3}
\raisebox{0.85em}[0pt][0pt]{Event} & 5,000 iterations & 10,000 iterations \\
\midrule
GW240426 & 12.5 & 20.5 \\
GW240920 & 14.1 & 23.1 \\
GW241225 & 13.9 & 22.5 \\
GW250114 & 14.2 & 23.3 \\
GW250118 & 14.9 & 23.8 \\
\bottomrule
\end{tabular*}
\end{table}

\begin{figure*}[t]
\centering
\vspace{-7pt}
\setlength{\abovecaptionskip}{2pt}
\includegraphics[width=\textwidth,trim=0 3bp 0 0,clip]{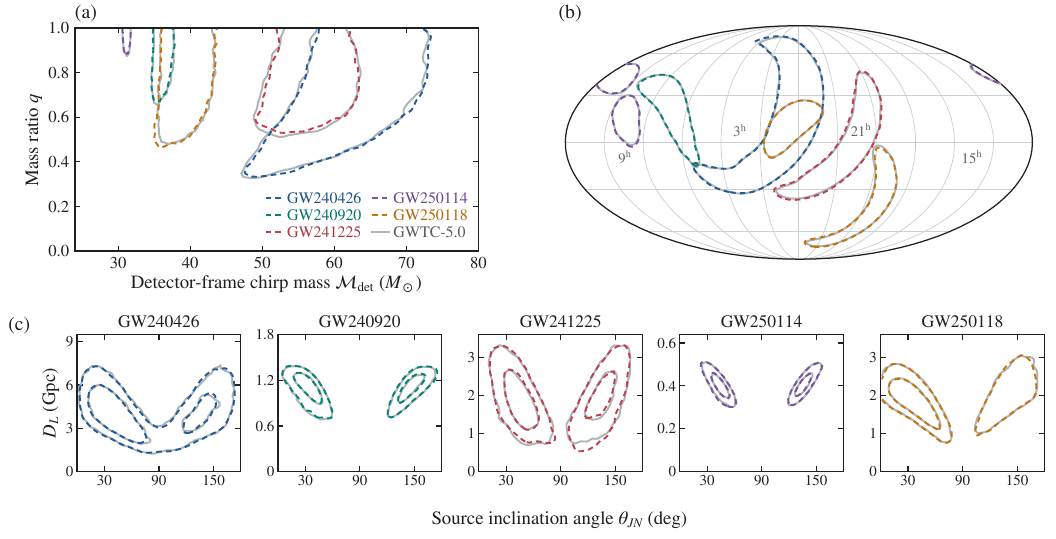}
\caption{Two-dimensional marginal posteriors for five GWTC-5.0 events, one primary run each. Colored dashed curves show the \gw{} posteriors after 10,000 iterations. Solid gray curves show the GWTC-5.0 posteriors. (a) Detector-frame chirp mass and mass ratio. (b) Sky position; right ascension increases to the left. (c) Luminosity distance and source inclination angle $\theta_{JN}$. The distance scale varies between events. Credible regions enclose 90\% probability in (a, b) and 50\%/90\% in (c).}
\label{fig:post}
\vspace{-14.496pt}
\end{figure*}

\textit{Computational performance.---}
The five primary runs in 55 dimensions took 113.1~min in total (Table~\ref{tab:time}). Over a nearly eightfold range in network SNR, wall times were 20.5--23.8~min per event (median 23.1~min). The timing includes the search for initial states using preprocessed strain data, warmup, 10,000 production iterations, output, and checks. On an Intel Core~i7-13700K, 24 worker processes generated waveforms. One NVIDIA GeForce RTX~4070~SUPER (12~GB) evaluated the network likelihood in double precision.

We replayed sets of 128 fixed proposals for four events. Batching eight levels instead of one increased throughput by a median factor of 2.40 for waveform generation and 5.37 for waveform reuse (Table~\ref{tab:time}). All batch sizes gave identical acceptance decisions (Supplemental Material, Sec.~\ref{sec:batching}).

\textit{Posterior comparisons.---}
For each event, we compare the marginal posteriors of 15 source parameters with their GWTC-5.0 counterparts~\cite{Zenodo20348005,*Zenodo20348006}. The two analyses use the same waveform family but process the strain data independently (Supplemental Material, Sec.~\ref{sec:selection}). From each marginal we extract the median and the width of the equal-tailed 90\% credible interval (5th--95th percentiles). We divide the absolute difference in each quantity by the corresponding catalog interval width. Across the 75 comparisons, the median normalized differences are 0.78\% and 1.12\%, respectively.

For GW250114, the highest-SNR event in our sample, the median luminosity distance is 403.7~Mpc in our analysis and 404.7~Mpc in the catalog. The medians differ by only 1.0~Mpc, whereas the catalog's 90\% credible interval is 156~Mpc wide. As Fig.~\ref{fig:post}(c) shows, both analyses recover the two branches of the joint posterior for distance and source inclination angle~\cite{2022PhRvD.106l3015R}. The posterior probability of a source inclination angle below 90 degrees is 56.73\% in our analysis and 52.43\% in the catalog, a difference of 4.3 percentage points (Supplemental Material, Sec.~\ref{sec:branches}).

We quantify agreement across all 15 one-dimensional (1D) and 105 pairwise two-dimensional (2D) marginal posteriors per event. For normalized probabilities $p_b$ and $r_b$ in a common set of bins, the overlap coefficient is~\cite{InmanBradley1989}
\begin{equation}
\mathcal O=\sum_b\min(p_b,r_b)=1-\tfrac12\sum_b|p_b-r_b|.
\label{eq:overlap}
\end{equation}
For the five primary runs, mean 1D and 2D overlaps with the catalog increased from 95.12\% and 88.39\% at 5,000 iterations to 95.96\% and 90.08\% at 10,000 iterations. Interpolation between output timestamps gave a median elapsed time of 14.1~min at 5,000 iterations. At fixed sample count, retaining every other iteration throughout the run gave a higher mean 2D overlap than using either half alone. The resulting overlap nearly matched that obtained with all iterations. Section~\ref{sec:overlap} gives this comparison and distances between unbinned distributions~\cite{Vallender1974}. Section~\ref{sec:checks} describes within-run and between-run diagnostics~\cite{1992StaSc...7..457G,2021BayAn..16..667V}. Individual-event results are in Tables~\ref{tab:runs}--\ref{tab:parameters}.

Three independent repeats per event (15 runs of 10,000 iterations) yielded mean 1D and 2D overlaps of 95.56\% and 89.72\% with GWTC-5.0. For GW250114, we repeated the primary run with the calibration coefficients fixed at their prior means, keeping the initial state and random seed unchanged. The two runs took 46.4~min in total. Their posterior medians for the luminosity distance differed by 0.71~Mpc. Across the four independent runs that jointly sampled source and calibration parameters, including the primary run, the medians spanned 4.93~Mpc (Supplemental Material, Sec.~\ref{sec:calibration}).

\textit{Conclusions.---}
With a multicore CPU and a single consumer-grade GPU, GWPT-CUDA completed 55-dimensional Bayesian analyses of five BBH mergers in under two hours using the full frequency grid. At 5,000 iterations (an estimated median of 14.1~min per event), the mean 1D and 2D posterior overlaps with GWTC-5.0 were 95.12\% and 88.39\%, respectively. For longer signals, distributing the frequency sum for each proposal across multiple CUDA thread blocks could further accelerate likelihood evaluation. Our open-source Python package GWPT-CUDA supports BBH parameter estimation from observed strain or simulated injections and is compatible with multiple waveform models and detector networks. At the current computational cost, we can reanalyze the same mergers with different waveform models and compare the resulting shifts in inferred masses with Monte Carlo fluctuations under each model. In the large catalogs expected from third-generation detectors~\cite{2021PhRvD.104d4003S}, such comparisons could test which peaks in the black hole mass spectrum persist across models and whether their positions shift by more than the statistical uncertainty.

\textit{Acknowledgments.---}
This work was supported by the National Natural Science Foundation of China under Grant No. 12675061; the National Key R$\&$D Program of China (No. 2024YFC2207400); the Polish National Science Centre grant 2023/50/A/ST9/00579.

\textit{Data and code availability.---}
The strain data are available from the Gravitational Wave Open Science Center (GWOSC) and the GWTC-5.0 posterior samples from Zenodo~\cite{Zenodo20348005}. The \gw{} source code, documentation, and usage examples are publicly available on \href{https://github.com/wutong-lab/GWPT-CUDA}{GitHub}. The accompanying archive includes analysis scripts, summary statistics, timing records, binned posterior counts, and validation tables. It excludes the raw strain data and the full set of GPU inputs.

\interlinepenalty=10000
\bibliography{references}

@ARTICLE{2025PhRvD.112d4001I,
       author = {{Islam}, Tousif and {Vajpeyi}, Avi and {Shaik}, Feroz H. and others},
        title = "{Analysis of GWTC-3 with fully precessing numerical relativity surrogate models}",
      journal = {\prd},
         year = 2025,
        month = aug,
       volume = {112},
       number = {4},
          eid = {044001},
        pages = {044001},
          doi = {10.1103/48ck-2fff},
archivePrefix = {arXiv},
       eprint = {2309.14473},
 primaryClass = {gr-qc},
       adsurl = {https://scixplorer.org/abs/2025PhRvD.112d4001I}
}

@ARTICLE{2025PhRvD.112h4004F,
       author = {{Fernando}, D. and {O'Shaughnessy}, Richard and {Williams}, Daniel},
        title = "{Efficient reanalysis of events from GWTC-3}",
      journal = {\prd},
         year = 2025,
        month = oct,
       volume = {112},
       number = {8},
          eid = {084004},
        pages = {084004},
          doi = {10.1103/ryf3-v63j},
archivePrefix = {arXiv},
       eprint = {2412.02999},
 primaryClass = {astro-ph.HE},
       adsurl = {https://scixplorer.org/abs/2025PhRvD.112h4004F}
}

@MISC{2026arXiv260527224T,
       author = {{The LIGO Scientific Collaboration} and {the Virgo Collaboration} and {the KAGRA Collaboration} and others},
        title = "{GWTC-5.0: Methods for Identifying and Characterizing Gravitational-wave Transients}",
         year = 2026,
        month = may,
          doi = {10.48550/arXiv.2605.27224},
archivePrefix = {arXiv},
       eprint = {2605.27224},
 primaryClass = {gr-qc},
       adsurl = {https://scixplorer.org/abs/2026arXiv260527224T}
}

@ARTICLE{2021PhRvL.127x1103D,
       author = {{Dax}, Maximilian and {Green}, Stephen R. and {Gair}, Jonathan and others},
        title = "{Real-Time Gravitational Wave Science with Neural Posterior Estimation}",
      journal = {\prl},
         year = 2021,
        month = dec,
       volume = {127},
       number = {24},
          eid = {241103},
        pages = {241103},
          doi = {10.1103/PhysRevLett.127.241103},
archivePrefix = {arXiv},
       eprint = {2106.12594},
 primaryClass = {gr-qc},
       adsurl = {https://scixplorer.org/abs/2021PhRvL.127x1103D}
}

@MISC{2026arXiv261206190N,
       author = {{Ng}, Thomas C.~K. and {Chan}, Robin and {Wouters}, Thibeau and others},
        title = "{Accelerating Bayesian inference of GWTC-4.0 with GPU-native samplers}",
         year = 2026,
        month = dec,
          doi = {10.48550/arXiv.2612.06190},
archivePrefix = {arXiv},
       eprint = {2612.06190},
 primaryClass = {gr-qc},
       adsurl = {https://scixplorer.org/abs/2026arXiv261206190N}
}

@ARTICLE{2026ApJ..1004L..22A,
       author = {{Abac}, A.~G. and {Abouelfettouh}, I. and {Acernese}, F. and others},
        title = "{GWTC-4.0: Updating the Gravitational-wave Transient Catalog with Observations from the First Part of the Fourth LIGO--Virgo--KAGRA Observing Run}",
      journal = {\apjl},
         year = 2026,
        month = jun,
       volume = {1004},
       number = {2},
          eid = {L22},
        pages = {L22},
          doi = {10.3847/2041-8213/ae2c74},
archivePrefix = {arXiv},
       eprint = {2508.18082},
 primaryClass = {gr-qc},
       adsurl = {https://scixplorer.org/abs/2026ApJ..1004L..22A}
}

@MISC{2026arXiv260527225T,
       author = {{The LIGO Scientific Collaboration} and {the Virgo Collaboration} and {the KAGRA Collaboration} and others},
        title = "{GWTC-5.0: Observations from the Second Part of the Fourth LIGO-Virgo-KAGRA Observing Run and Updates to the Gravitational-Wave Transient Catalog}",
         year = 2026,
        month = may,
          doi = {10.48550/arXiv.2605.27225},
archivePrefix = {arXiv},
       eprint = {2605.27225},
 primaryClass = {gr-qc},
       adsurl = {https://scixplorer.org/abs/2026arXiv260527225T}
}

@ARTICLE{2024PNAS..12116474C,
       author = {{Chaudhary}, Sushant Sharma and {Toivonen}, Andrew and {Waratkar}, Gaurav and others},
        title = "{Low-latency gravitational wave alert products and their performance at the time of the fourth LIGO-Virgo-KAGRA observing run}",
      journal = {Proc. Natl. Acad. Sci. U.S.A.},
         year = 2024,
        month = apr,
       volume = {121},
       number = {18},
          eid = {e2316474121},
        pages = {e2316474121},
          doi = {10.1073/pnas.2316474121},
archivePrefix = {arXiv},
       eprint = {2308.04545},
 primaryClass = {astro-ph.HE},
       adsurl = {https://scixplorer.org/abs/2024PNAS..12116474C}
}

@ARTICLE{2020JCAP...03..050M,
       author = {{Maggiore}, Michele and {Van Den Broeck}, Chris and {Bartolo}, Nicola and others},
        title = "{Science case for the Einstein telescope}",
      journal = {\jcap},
         year = 2020,
        month = mar,
       volume = {2020 (03)},
       number = {3},
          eid = {050},
        pages = {050},
          doi = {10.1088/1475-7516/2020/03/050},
archivePrefix = {arXiv},
       eprint = {1912.02622},
 primaryClass = {astro-ph.CO},
       adsurl = {https://scixplorer.org/abs/2020JCAP...03..050M}
}

@ARTICLE{2025PhRvD.112h4039H,
       author = {{Hu}, Qian and {Veitch}, John},
        title = "{Costs of Bayesian parameter estimation in third-generation gravitational wave detectors: An assessment of current acceleration methods}",
      journal = {\prd},
         year = 2025,
        month = oct,
       volume = {112},
       number = {8},
          eid = {084039},
        pages = {084039},
          doi = {10.1103/dj7k-tk37},
archivePrefix = {arXiv},
       eprint = {2412.02651},
 primaryClass = {gr-qc},
       adsurl = {https://scixplorer.org/abs/2025PhRvD.112h4039H}
}

@ARTICLE{2021PhRvD.104d4003S,
       author = {{Samajdar}, Anuradha and {Janquart}, Justin and {Van Den Broeck}, Chris and {Dietrich}, Tim},
        title = "{Biases in parameter estimation from overlapping gravitational-wave signals in the third-generation detector era}",
      journal = {\prd},
         year = 2021,
        month = aug,
       volume = {104},
       number = {4},
          eid = {044003},
        pages = {044003},
          doi = {10.1103/PhysRevD.104.044003},
archivePrefix = {arXiv},
       eprint = {2102.07544},
 primaryClass = {gr-qc},
       adsurl = {https://scixplorer.org/abs/2021PhRvD.104d4003S}
}

@ARTICLE{2015PhRvD..91d2003V,
       author = {{Veitch}, J. and {Raymond}, V. and {Farr}, B. and others},
        title = "{Parameter estimation for compact binaries with ground-based gravitational-wave observations using the LALInference software library}",
      journal = {\prd},
         year = 2015,
        month = feb,
       volume = {91},
       number = {4},
          eid = {042003},
        pages = {042003},
          doi = {10.1103/PhysRevD.91.042003},
archivePrefix = {arXiv},
       eprint = {1409.7215},
 primaryClass = {gr-qc},
       adsurl = {https://scixplorer.org/abs/2015PhRvD..91d2003V}
}

@ARTICLE{2019ApJS..241...27A,
       author = {{Ashton}, Gregory and {H{\"u}bner}, Moritz and {Lasky}, Paul D. and others},
        title = "{BILBY: A User-friendly Bayesian Inference Library for Gravitational-wave Astronomy}",
      journal = {\apjs},
         year = 2019,
        month = apr,
       volume = {241},
       number = {2},
          eid = {27},
        pages = {27},
          doi = {10.3847/1538-4365/ab06fc},
archivePrefix = {arXiv},
       eprint = {1811.02042},
 primaryClass = {astro-ph.IM},
       adsurl = {https://scixplorer.org/abs/2019ApJS..241...27A}
}

@ARTICLE{2015PhRvL.114g1104C,
       author = {{Canizares}, Priscilla and {Field}, Scott E. and {Gair}, Jonathan and others},
        title = "{Accelerated Gravitational Wave Parameter Estimation with Reduced Order Modeling}",
      journal = {\prl},
         year = 2015,
        month = feb,
       volume = {114},
       number = {7},
          eid = {071104},
        pages = {071104},
          doi = {10.1103/PhysRevLett.114.071104},
archivePrefix = {arXiv},
       eprint = {1404.6284},
 primaryClass = {gr-qc},
       adsurl = {https://scixplorer.org/abs/2015PhRvL.114g1104C}
}

@MISC{2018arXiv180608792Z,
       author = {{Zackay}, Barak and {Dai}, Liang and {Venumadhav}, Tejaswi},
        title = "{Relative Binning and Fast Likelihood Evaluation for Gravitational Wave Parameter Estimation}",
         year = 2018,
        month = jun,
          doi = {10.48550/arXiv.1806.08792},
archivePrefix = {arXiv},
       eprint = {1806.08792},
 primaryClass = {\mbox{astro-ph.IM}},
       adsurl = {https://scixplorer.org/abs/2018arXiv180608792Z}
}

@ARTICLE{2021PhRvD.104l3030L,
       author = {{Leslie}, Nathaniel and {Dai}, Liang and {Pratten}, Geraint},
        title = "{Mode-by-mode relative binning: Fast likelihood estimation for gravitational waveforms with spin-orbit precession and multiple harmonics}",
      journal = {\prd},
         year = 2021,
        month = dec,
       volume = {104},
       number = {12},
          eid = {123030},
        pages = {123030},
          doi = {10.1103/PhysRevD.104.123030},
archivePrefix = {arXiv},
       eprint = {2109.09872},
 primaryClass = {astro-ph.IM},
       adsurl = {https://scixplorer.org/abs/2021PhRvD.104l3030L}
}

@ARTICLE{2021PhRvD.104d4062M,
       author = {{Morisaki}, Soichiro},
        title = "{Accelerating parameter estimation of gravitational waves from compact binary coalescence using adaptive frequency resolutions}",
      journal = {\prd},
         year = 2021,
        month = aug,
       volume = {104},
       number = {4},
          eid = {044062},
        pages = {044062},
          doi = {10.1103/PhysRevD.104.044062},
archivePrefix = {arXiv},
       eprint = {2104.07813},
 primaryClass = {gr-qc},
       adsurl = {https://scixplorer.org/abs/2021PhRvD.104d4062M}
}

@ARTICLE{2020PhRvD.102j4057G,
       author = {{Green}, Stephen R. and {Simpson}, Christine and {Gair}, Jonathan},
        title = "{Gravitational-wave parameter estimation with autoregressive neural network flows}",
      journal = {\prd},
         year = 2020,
        month = nov,
       volume = {102},
       number = {10},
          eid = {104057},
        pages = {104057},
          doi = {10.1103/PhysRevD.102.104057},
archivePrefix = {arXiv},
       eprint = {2002.07656},
 primaryClass = {astro-ph.IM},
       adsurl = {https://scixplorer.org/abs/2020PhRvD.102j4057G}
}

@ARTICLE{2023PhRvL.130q1403D,
       author = {{Dax}, Maximilian and {Green}, Stephen R. and {Gair}, Jonathan and others},
        title = "{Neural Importance Sampling for Rapid and Reliable Gravitational-Wave Inference}",
      journal = {\prl},
         year = 2023,
        month = apr,
       volume = {130},
       number = {17},
          eid = {171403},
        pages = {171403},
          doi = {10.1103/PhysRevLett.130.171403},
archivePrefix = {arXiv},
       eprint = {2210.05686},
 primaryClass = {gr-qc},
       adsurl = {https://scixplorer.org/abs/2023PhRvL.130q1403D}
}

@ARTICLE{2025PhRvL.135g1401V,
       author = {{Vallisneri}, Michele and {Crisostomi}, Marco and {Johnson}, Aaron D. and {Meyers}, Patrick M.},
        title = "{Rapid Parameter Estimation for Pulsar-Timing-Array Datasets with Variational Inference and Normalizing Flows}",
      journal = {\prl},
         year = 2025,
        month = aug,
       volume = {135},
       number = {7},
          eid = {071401},
        pages = {071401},
          doi = {10.1103/p3f7-rbmv},
archivePrefix = {arXiv},
       eprint = {2405.08857},
 primaryClass = {gr-qc},
       adsurl = {https://scixplorer.org/abs/2025PhRvL.135g1401V}
}

@ARTICLE{2019PhRvD.100d3030T,
       author = {{Talbot}, Colm and {Smith}, Rory and {Thrane}, Eric and {Poole}, Gregory B.},
        title = "{Parallelized inference for gravitational-wave astronomy}",
      journal = {\prd},
         year = 2019,
        month = aug,
       volume = {100},
       number = {4},
          eid = {043030},
        pages = {043030},
          doi = {10.1103/PhysRevD.100.043030},
archivePrefix = {arXiv},
       eprint = {1904.02863},
 primaryClass = {astro-ph.IM},
       adsurl = {https://scixplorer.org/abs/2019PhRvD.100d3030T}
}

@ARTICLE{2019PhRvD..99h4026W,
       author = {{Wysocki}, D. and {O'Shaughnessy}, R. and {Lange}, Jacob and {Fang}, Yao-Lung L.},
        title = "{Accelerating parameter inference with graphics processing units}",
      journal = {\prd},
         year = 2019,
        month = apr,
       volume = {99},
       number = {8},
          eid = {084026},
        pages = {084026},
          doi = {10.1103/PhysRevD.99.084026},
archivePrefix = {arXiv},
       eprint = {1902.04934},
 primaryClass = {astro-ph.IM},
       adsurl = {https://scixplorer.org/abs/2019PhRvD..99h4026W}
}

@ARTICLE{2026RASTI...5ag034P,
       author = {{Prathaban}, Metha and {Yallup}, David and {Alvey}, James and others},
        title = "{Gravitational-wave inference at GPU speed: a bilby-like nested sampling kernel within blackjax-ns}",
      journal = {RAS Tech. Instrum.},
         year = 2026,
        month = jan,
       volume = {5},
          eid = {rzag034},
        pages = {rzag034},
          doi = {10.1093/rasti/rzag034},
archivePrefix = {arXiv},
       eprint = {2509.04336},
 primaryClass = {gr-qc},
       adsurl = {https://scixplorer.org/abs/2026RASTI...5ag034P}
}

@MISC{2026arXiv260728265Y,
       author = {{Yallup}, David and {Prathaban}, Metha and {Alvey}, James and others},
        title = "{Ab Initio Real-Time Gravitational-Wave Parameter Estimation}",
         year = 2026,
        month = jul,
          doi = {10.48550/arXiv.2607.28265},
archivePrefix = {arXiv},
       eprint = {2607.28265},
 primaryClass = {gr-qc},
       adsurl = {https://scixplorer.org/abs/2026arXiv260728265Y}
}

@ARTICLE{2025PhRvD.111b4060K,
       author = {{Katz}, Michael L. and {Karnesis}, Nikolaos and {Korsakova}, Natalia and {Gair}, Jonathan R. and {Stergioulas}, Nikolaos},
        title = "{Efficient GPU-accelerated multisource global fit pipeline for LISA data analysis}",
      journal = {\prd},
         year = 2025,
        month = jan,
       volume = {111},
       number = {2},
          eid = {024060},
        pages = {024060},
          doi = {10.1103/PhysRevD.111.024060},
archivePrefix = {arXiv},
       eprint = {2405.04690},
 primaryClass = {gr-qc},
       adsurl = {https://scixplorer.org/abs/2025PhRvD.111b4060K}
}

@ARTICLE{1996JPSJ...65.1604H,
       author = {{Hukushima}, Koji and {Nemoto}, Koji},
        title = "{Exchange Monte Carlo Method and  Application to Spin Glass Simulations}",
      journal = {J. Phys. Soc. Jpn.},
         year = 1996,
        month = jun,
       volume = {65},
       number = {6},
        pages = {1604},
          doi = {10.1143/JPSJ.65.1604},
archivePrefix = {arXiv},
       eprint = {cond-mat/9512035},
 primaryClass = {cond-mat},
       adsurl = {https://scixplorer.org/abs/1996JPSJ...65.1604H}
}

@ARTICLE{2016MNRAS.455.1919V,
       author = {{Vousden}, W.~D. and {Farr}, W.~M. and {Mandel}, I.},
        title = "{Dynamic temperature selection for parallel tempering in Markov chain Monte Carlo simulations}",
      journal = {\mnras},
         year = 2016,
        month = jan,
       volume = {455},
       number = {2},
        pages = {1919-1937},
          doi = {10.1093/mnras/stv2422},
archivePrefix = {arXiv},
       eprint = {1501.05823},
 primaryClass = {astro-ph.IM},
       adsurl = {https://scixplorer.org/abs/2016MNRAS.455.1919V}
}

@ARTICLE{2021MNRAS.507.2037A,
       author = {{Ashton}, G. and {Talbot}, C.},
        title = "{BILBY-MCMC: an MCMC sampler for gravitational-wave inference}",
      journal = {\mnras},
         year = 2021,
        month = oct,
       volume = {507},
       number = {2},
        pages = {2037-2051},
          doi = {10.1093/mnras/stab2236},
archivePrefix = {arXiv},
       eprint = {2106.08730},
 primaryClass = {gr-qc},
       adsurl = {https://scixplorer.org/abs/2021MNRAS.507.2037A}
}

@ARTICLE{1970Bimka..57...97H,
       author = {{Hastings}, W.~K.},
        title = "{Monte Carlo Sampling Methods using Markov Chains and their Applications}",
      journal = {Biometrika},
         year = 1970,
        month = apr,
       volume = {57},
       number = {1},
        pages = {97-109},
          doi = {10.1093/biomet/57.1.97},
       adsurl = {https://scixplorer.org/abs/1970Bimka..57...97H}
}

@MISC{LALSuite2018,
       author = {{LIGO Scientific Collaboration}},
        title = {{LIGO Algorithm Library}},
 howpublished = {LALSuite},
         year = 2018,
          doi = {10.7935/GT1W-FZ16},
          url = {https://doi.org/10.7935/GT1W-FZ16}
}

@ARTICLE{2012PhRvD..85f4034V,
       author = {{Vitale}, Salvatore and {Del Pozzo}, Walter and {Li}, Tjonnie G.~F. and others},
        title = "{Effect of calibration errors on Bayesian parameter estimation for gravitational wave signals from inspiral binary systems in the advanced detectors era}",
      journal = {\prd},
         year = 2012,
        month = mar,
       volume = {85},
       number = {6},
          eid = {064034},
        pages = {064034},
          doi = {10.1103/PhysRevD.85.064034},
archivePrefix = {arXiv},
       eprint = {1111.3044},
 primaryClass = {gr-qc},
       adsurl = {https://scixplorer.org/abs/2012PhRvD..85f4034V}
}

@ARTICLE{1994PhRvD..49.2658C,
       author = {{Cutler}, Curt and {Flanagan}, {\'E}anna E.},
        title = "{Gravitational waves from merging compact binaries: How accurately can one extract the binary's parameters from the inspiral waveform?}",
      journal = {\prd},
         year = 1994,
        month = mar,
       volume = {49},
       number = {6},
        pages = {2658-2697},
          doi = {10.1103/PhysRevD.49.2658},
archivePrefix = {arXiv},
       eprint = {gr-qc/9402014},
 primaryClass = {gr-qc},
       adsurl = {https://scixplorer.org/abs/1994PhRvD..49.2658C}
}

@ARTICLE{2020CQGra..37e5002A,
       author = {{Abbott}, B.~P. and {Abbott}, R. and {Abbott}, T.~D. and others},
        title = "{A guide to LIGO-Virgo detector noise and extraction of transient gravitational-wave signals}",
      journal = {Classical Quantum Gravity},
         year = 2020,
        month = mar,
       volume = {37},
       number = {5},
          eid = {055002},
        pages = {055002},
          doi = {10.1088/1361-6382/ab685e},
archivePrefix = {arXiv},
       eprint = {1908.11170},
 primaryClass = {gr-qc},
       adsurl = {https://scixplorer.org/abs/2020CQGra..37e5002A}
}

@ARTICLE{2015PhRvD..92b3002P,
       author = {{Pankow}, C. and {Brady}, P. and {Ochsner}, E. and {O'Shaughnessy}, R.},
        title = "{Novel scheme for rapid parallel parameter estimation of gravitational waves from compact binary coalescences}",
      journal = {\prd},
         year = 2015,
        month = jul,
       volume = {92},
       number = {2},
          eid = {023002},
        pages = {023002},
          doi = {10.1103/PhysRevD.92.023002},
archivePrefix = {arXiv},
       eprint = {1502.04370},
 primaryClass = {gr-qc},
       adsurl = {https://scixplorer.org/abs/2015PhRvD..92b3002P}
}

@ARTICLE{2024PhRvD.110d4010R,
       author = {{Roulet}, Javier and {Mushkin}, Jonathan and {Wadekar}, Digvijay and others},
        title = "{Fast marginalization algorithm for optimizing gravitational wave detection, parameter estimation, and sky localization}",
      journal = {\prd},
         year = 2024,
        month = aug,
       volume = {110},
       number = {4},
          eid = {044010},
        pages = {044010},
          doi = {10.1103/PhysRevD.110.044010},
archivePrefix = {arXiv},
       eprint = {2404.02435},
 primaryClass = {gr-qc},
       adsurl = {https://scixplorer.org/abs/2024PhRvD.110d4010R}
}

@ARTICLE{Cotter2013STS,
       author = {{Cotter}, S.~L. and {Roberts}, G.~O. and {Stuart}, A.~M. and {White}, D.},
        title = {{MCMC Methods for Functions: Modifying Old Algorithms to Make Them Faster}},
      journal = {Stat. Sci.},
         year = 2013,
        month = aug,
       volume = {28},
       number = {3},
        pages = {424--446},
          doi = {10.1214/13-STS421}
}

@MISC{Zenodo20348005,
       author = {{LIGO Scientific Collaboration and Virgo Collaboration and KAGRA Collaboration}},
        title = {{GWTC-5.0: Parameter estimation data release (Part 1 of 2)}},
 howpublished = {Zenodo},
         year = 2026,
          doi = {10.5281/zenodo.20348005},
          url = {https://doi.org/10.5281/zenodo.20348005}
}

@MISC{Zenodo20348006,
       author = {{LIGO Scientific Collaboration and Virgo Collaboration and KAGRA Collaboration}},
        title = {{GWTC-5.0: Parameter estimation data release (Part 2 of 2)}},
 howpublished = {Zenodo},
         year = 2026,
          doi = {10.5281/zenodo.20348006},
          url = {https://doi.org/10.5281/zenodo.20348006}
}

@ARTICLE{2015CQGra..32g4001L,
       author = {{LIGO Scientific Collaboration} and {Aasi}, J. and {Abbott}, B.~P. and others},
        title = "{Advanced LIGO}",
      journal = {Classical Quantum Gravity},
         year = 2015,
        month = apr,
       volume = {32},
       number = {7},
          eid = {074001},
        pages = {074001},
          doi = {10.1088/0264-9381/32/7/074001},
archivePrefix = {arXiv},
       eprint = {1411.4547},
 primaryClass = {gr-qc},
       adsurl = {https://scixplorer.org/abs/2015CQGra..32g4001L}
}

@ARTICLE{2021PhRvD.103j4056P,
       author = {{Pratten}, Geraint and {Garc{\'\i}a-Quir{\'o}s}, Cecilio and {Colleoni}, Marta and others},
        title = "{Computationally efficient models for the dominant and subdominant harmonic modes of precessing binary black holes}",
      journal = {\prd},
         year = 2021,
        month = may,
       volume = {103},
       number = {10},
          eid = {104056},
        pages = {104056},
          doi = {10.1103/PhysRevD.103.104056},
archivePrefix = {arXiv},
       eprint = {2004.06503},
 primaryClass = {gr-qc},
       adsurl = {https://scixplorer.org/abs/2021PhRvD.103j4056P}
}

@ARTICLE{2020PhRvD.102f4002G,
       author = {{Garc{\'\i}a-Quir{\'o}s}, Cecilio and {Colleoni}, Marta and {Husa}, Sascha and others},
        title = "{Multimode frequency-domain model for the gravitational wave signal from nonprecessing black-hole binaries}",
      journal = {\prd},
         year = 2020,
        month = sep,
       volume = {102},
       number = {6},
          eid = {064002},
        pages = {064002},
          doi = {10.1103/PhysRevD.102.064002},
archivePrefix = {arXiv},
       eprint = {2001.10914},
 primaryClass = {gr-qc},
       adsurl = {https://scixplorer.org/abs/2020PhRvD.102f4002G}
}

@ARTICLE{2025PhRvD.111j4019C,
       author = {{Colleoni}, Marta and {Ramis Vidal}, Felip A. and {Garc{\'\i}a-Quir{\'o}s}, Cecilio and {Ak{\c{c}}ay}, Sarp and {Bera}, Sayantani},
        title = "{Fast frequency-domain gravitational waveforms for precessing binaries with a new twist}",
      journal = {\prd},
         year = 2025,
        month = may,
       volume = {111},
       number = {10},
          eid = {104019},
        pages = {104019},
          doi = {10.1103/PhysRevD.111.104019},
archivePrefix = {arXiv},
       eprint = {2412.16721},
 primaryClass = {gr-qc},
       adsurl = {https://scixplorer.org/abs/2025PhRvD.111j4019C}
}

@ARTICLE{2020MNRAS.493.3132S,
       author = {{Speagle}, Joshua S.},
        title = "{DYNESTY: a dynamic nested sampling package for estimating Bayesian posteriors and evidences}",
      journal = {\mnras},
         year = 2020,
        month = apr,
       volume = {493},
       number = {3},
        pages = {3132-3158},
          doi = {10.1093/mnras/staa278},
archivePrefix = {arXiv},
       eprint = {1904.02180},
 primaryClass = {astro-ph.IM},
       adsurl = {https://scixplorer.org/abs/2020MNRAS.493.3132S}
}

@ARTICLE{2022PhRvD.106l3015R,
       author = {{Roulet}, Javier and {Olsen}, Seth and {Mushkin}, Jonathan and others},
        title = "{Removing degeneracy and multimodality in gravitational wave source parameters}",
      journal = {\prd},
         year = 2022,
        month = dec,
       volume = {106},
       number = {12},
          eid = {123015},
        pages = {123015},
          doi = {10.1103/PhysRevD.106.123015},
archivePrefix = {arXiv},
       eprint = {2207.03508},
 primaryClass = {gr-qc},
       adsurl = {https://scixplorer.org/abs/2022PhRvD.106l3015R}
}

@ARTICLE{InmanBradley1989,
       author = {{Inman}, Henry~F. and {Bradley}, Jr., Edwin~L.},
        title = {{The overlapping coefficient as a measure of agreement between probability distributions and point estimation of the overlap of two normal densities}},
      journal = {Commun. Stat. Theory Methods},
         year = 1989,
        month = jan,
       volume = {18},
       number = {10},
        pages = {3851--3874},
          doi = {10.1080/03610928908830127}
}

@ARTICLE{Vallender1974,
       author = {{Vallender}, S.~S.},
        title = {{Calculation of the Wasserstein Distance Between Probability Distributions on the Line}},
      journal = {Theory Probab. Appl.},
         year = 1974,
        month = sep,
       volume = {18},
       number = {4},
        pages = {784--786},
          doi = {10.1137/1118101}
}

@ARTICLE{1992StaSc...7..457G,
       author = {{Gelman}, Andrew and {Rubin}, Donald B.},
        title = "{Inference from Iterative Simulation Using Multiple Sequences}",
      journal = {Stat. Sci.},
         year = 1992,
        month = jan,
       volume = {7},
        pages = {457-472},
          doi = {10.1214/ss/1177011136},
       adsurl = {https://scixplorer.org/abs/1992StaSc...7..457G}
}

@ARTICLE{2021BayAn..16..667V,
       author = {{Vehtari}, Aki and {Gelman}, Andrew and {Simpson}, Daniel and {Carpenter}, Bob and {B{\"u}rkner}, Paul-Christian},
        title = "{Rank-normalization, folding, and localization: An improved R-hat for assessing convergence of MCMC (with Discussion)}",
      journal = {Bayesian Anal.},
         year = 2021,
        month = jun,
       volume = {16},
       number = {2},
        pages = {667-718},
          doi = {10.1214/20-BA1221},
archivePrefix = {arXiv},
       eprint = {1903.08008},
 primaryClass = {stat.CO},
       adsurl = {https://scixplorer.org/abs/2021BayAn..16..667V}
}

@MISC{2026arXiv260516425L,
       author = {{Liu}, Tonghua and {Shao}, Chenggang and {Liao}, Kai},
        title = "{Polarization Birefringence and Waveform Systematics in GW231123}",
         year = 2026,
        month = may,
          doi = {10.48550/arXiv.2605.16425},
archivePrefix = {arXiv},
       eprint = {2605.16425},
 primaryClass = {astro-ph.HE},
       adsurl = {https://scixplorer.org/abs/2026arXiv260516425L}
}

@ARTICLE{2026PhRvD.113h3009L,
       author = {{Liu}, Tonghua and {Liao}, Kai},
        title = "{Improved identification of strongly lensed gravitational waves with host galaxy locations}",
      journal = {\prd},
         year = 2026,
        month = apr,
       volume = {113},
       number = {8},
          eid = {083009},
        pages = {083009},
          doi = {10.1103/6l3p-xztj},
archivePrefix = {arXiv},
       eprint = {2512.10344},
 primaryClass = {astro-ph.CO},
       adsurl = {https://scixplorer.org/abs/2026PhRvD.113h3009L}
}

@ARTICLE{2026A&A...714A.436W,
       author = {{Wu}, Hengyu and {Liu}, Tonghua and {Liao}, Kai},
        title = "{Identification of lensed gravitational-wave beat patterns by LISA}",
      journal = {Astron. Astrophys.},
         year = 2026,
        month = oct,
       volume = {714},
          eid = {A436},
        pages = {A436},
          doi = {10.1051/0004-6361/202661374},
archivePrefix = {arXiv},
       eprint = {2606.12792},
 primaryClass = {astro-ph.CO},
       adsurl = {https://scixplorer.org/abs/2026A&A...714A.436W}
}
\interlinepenalty=0
\onecolumngrid

\twocolumngrid
\makeatletter
\renewcommand{\section}{\@startsection{section}{1}{\z@}
  {10pt plus 2pt minus 1pt}{5pt}{\normalfont\small\bfseries\centering}}
\renewcommand{\subsection}{\@startsection{subsection}{2}{\z@}
  {8pt plus 2pt minus 1pt}{4pt}{\normalfont\small\bfseries\centering}}
\@booleantrue\raggedcolumn@sw
\makeatother
\setlength{\textfloatsep}{10pt plus 2pt minus 2pt}
\setlength{\floatsep}{8pt plus 2pt minus 2pt}
\setlength{\intextsep}{8pt plus 2pt minus 2pt}

\section*{Supplemental Material}
\label{sec:supplement}
\setcounter{secnumdepth}{2}
\setcounter{section}{0}\setcounter{subsection}{0}
\renewcommand{\thesection}{S\arabic{section}}
\renewcommand{\thesubsection}{\thesection.\arabic{subsection}}
\makeatletter
\renewcommand{\p@subsection}{}
\makeatother
\renewcommand{\theHsection}{supp.\arabic{section}}
\renewcommand{\theHsubsection}{\theHsection.\arabic{subsection}}
\setcounter{equation}{0}\setcounter{figure}{0}\setcounter{table}{0}
\renewcommand{\theequation}{S\arabic{equation}}
\renewcommand{\thefigure}{S\arabic{figure}}
\renewcommand{\thetable}{S\arabic{table}}
\renewcommand{\theHequation}{S\arabic{equation}}
\renewcommand{\theHfigure}{S\arabic{figure}}
\renewcommand{\theHtable}{S\arabic{table}}

\section{Sampling the luminosity distance}\label{sec:distance}
Let $y$ denote all parameters except the luminosity distance. With those parameters fixed, define $u=D_0/D_L$, where $D_0=500$ Mpc is the reference distance at which the waveform amplitude is specified. Completing the square in Eq.~(\ref{eq:coeff}) gives
\begin{equation*}
 \ell=\frac{1}{2}\left(\frac{A^2}{B}-z^2\right),\qquad
 z=u\sqrt B-\frac{A}{\sqrt B}.
\end{equation*}
The inverse map and Jacobian are
\begin{equation}\label{eq:distance-jacobian}
 D_L=\frac{D_0\sqrt{B(y)}}{z+A(y)/\sqrt{B(y)}}, \quad
 \left|\frac{\partial D_L}{\partial z}\right|=\frac{D_L^2}{D_0\sqrt{B(y)}} .
\end{equation}
At inverse temperature $\beta$ we use the \href{https://doi.org/10.1214/13-STS421}{Gaussian proposal}
\begin{equation*}
 z'=\sqrt{1-\rho^2}\,z+\frac{\rho}{\sqrt{\beta}}\,\xi,
 \qquad \xi\sim{\cal N}(0,1),
\end{equation*}
where $\rho$ is the step size. This proposal is reversible for a density $\propto\exp(-\beta z^2/2)$. In the acceptance ratio the likelihood cancels, leaving the ratio of $\pi(y,D_L)D_L^2$ at the proposed and current distances. Equation (\ref{eq:distance-jacobian}) gives the full absolute Jacobian $|\partial D_L/\partial z|$; after common factors cancel, the distance-dependent factor left in the ratio is $D_L^2$. Points outside the prior support are rejected.

\section{Waveform and priors}\label{sec:waveform}
For all five events we use \mbox{\approximant}. We set \texttt{PhenomXPrecVersion} to 320, \texttt{PhenomXPFinalSpinMod} to 2, \texttt{PhenomXHMReleaseVersion} to 122022, and $f_{\rm ref}=20$~Hz. In detector-frame chirp-mass and mass-ratio coordinates the prior density is proportional to $\Mc_{\rm det}(1+q)^{2/5}q^{-6/5}$; spin magnitudes are uniform on $[0,0.99]$, spin directions are isotropic, and distance priors are tabulated. For each detector, we assign Gaussian priors to the calibration coefficients at ten amplitude and ten phase nodes (40 coefficients in total). With 8 s segments, $\Delta f=0.125$ Hz; including endpoints, the 20--448 Hz band has 3425 bins.

\section{Initialization and sampling}\label{sec:initialization}
For each run, initialization uses four independent \href{https://arxiv.org/abs/1604.00772}{covariance-matrix-adaptation} searches, each starting from 512 candidates and evolving 32 for 600 generations. We initialize the cold ensemble for 512 iterations, adapt the temperature ladder for 512 iterations and proposal settings for 1,024, and discard 512--1,024 initial iterations. In addition to the standard \href{https://doi.org/10.1007/s11222-006-8769-1}{differential evolution} update, the sampler makes one joint proposal for each of the 256 states every 32 iterations. With these 312 additional proposal rounds included, the number of pairs of plus and cross polarization waveforms generated per event is
\begin{equation*}
 N_{\mathrm{wf}}=256\,(10\,000+312)=2\,639\,872.
\end{equation*}

\section{Cross-temperature batching}\label{sec:batching}
We time the four-event replay in Table~\ref{tab:time} separately from the five primary runs. Batches spanning 1, 2, 4, and 8 temperature levels contain 16, 32, 64, and 128 candidates, respectively. For each event and each update path (waveform generation or reuse), we first perform four warmup sets and then time 24 sets of 128 candidates. Across the four events and two paths, the timed runs therefore cover $4\times2\times24\times128=24{,}576$ candidate evaluations per batch size. Each batch size is tested on the same candidates. For each event and path, we use each of the 24 orderings of the four batch sizes once. We alternate the order of the two paths.
Evaluating one level at a time requires eight calls for the 128 candidates. Batching across temperatures reduces this to four, two, or one. When generating waveforms, each CPU task handles two candidates. The baseline thus supplies 8 tasks per call, and a batch spanning all eight levels supplies 64 tasks to the 24 waveform worker processes. We time each evaluation from the call to synchronization of the compute stream. Input slicing precedes timing, and concatenation and acceptance checks follow it. For each set we divide the total time for the eight baseline calls by the time for the same 128 candidates at the specified batch size. We take the median of the 24 paired ratios for each event. For batches spanning all eight levels, the median (range) across events is 2.40 (2.29--2.54) for waveform generation and 5.37 (5.35--5.37) for waveform reuse. Batching all eight levels is faster in all 192 paired sets (96 per path). All $24{,}576\times3=73{,}728$ acceptance-decision comparisons between the other three settings and the baseline agree.
The first path generates both polarizations for each candidate. The second reuses the cached polarizations and recomputes the detector projection and both inner products after changes in sky position, arrival time, and polarization angle. Only a distance update with all other parameters fixed can reuse stored inner products.

\section{Effect of batching on the analysis of GW240426}\label{sec:batching-event}
For GW240426, cross-temperature batching reduced the total wall time from 41.80 to 20.46 min (factor 2.04), and the time for 10,000 production iterations from 33.34 to 15.78 min (factor 2.11). The control and batched runs used the same machine and event input. Only the grouping of likelihood evaluations in tempering updates and joint proposals differed. All saved cold-chain samples and log likelihood ratios were identical, as were the counts of waveforms, proposals, and exchanges.

\section{Computational cost and accuracy of waveform reuse}\label{sec:reuse}
We simulate observations of $N$ binaries with the Hanford and Livingston detectors to measure the savings from reusing waveforms and inner products (Table~\ref{tab:reuse}). For the simulations, GWPT-CUDA assigns one CUDA block to each proposal--detector pair. For the event analyses and the timing measurements in Table~\ref{tab:time}, a single block per projection processes both detectors. For each binary we evaluate the likelihood at the initial parameters and after each of three updates. We first vary sky position, arrival time, and polarization angle together, then the calibration coefficients, and finally the luminosity distance. With reuse, these $4N$ evaluations require only $N$ waveform pairs and $3N$ projections. All configurations use 24 CPU waveform workers. After warmup, we time 12 repetitions in balanced order, including transfers between the CPU and GPU.
Table~\ref{tab:reuse} reports timings and timing ratios; the log likelihood ratios computed in these timing experiments differ from full CPU recomputation by less than $5.6\times10^{-11}$ in absolute value. In a separate check, we perturb 40 calibration coefficients at four search solutions for each of five events, giving 20 test points. The maximum absolute discrepancy between Eq.~(\ref{eq:coeff}) and direct summation is $1.36\times10^{-12}$; regenerating all 1,280 final states (256 per event) gives the same value.

\onecolumngrid
\begin{widegridtable}
\caption{Median time (ms) for $4N$ likelihood evaluations on simulated data. Columns compare CPU and CUDA projection and inner-product calculations under full recomputation (A, C) and reuse (B, D). Times exclude sampler updates and temperature exchanges.}\label{tab:reuse}
\centering
\begin{tabular*}{.96\linewidth}{@{\extracolsep{\fill}}rrrrrrr@{}}
\toprule
&\multicolumn{2}{c}{CPU}&\multicolumn{2}{c}{CUDA}&\multicolumn{2}{c}{Time ratios}\\
\cmidrule(lr){2-3}\cmidrule(lr){4-5}\cmidrule(lr){6-7}
$N$ & A (full)& B (reuse)& C (full)& D (reuse)& A/D & B/D\\
\midrule
\costrows
\bottomrule
\end{tabular*}
\end{widegridtable}
\begin{widegridtable}
\caption{Elapsed time and mean overlap with GWTC-5.0 for the five primary runs (15 one-dimensional and 105 two-dimensional marginals per event). $\rho_{\rm net}$ is the network matched-filter signal-to-noise ratio from the \href{https://gwosc.org/eventapi/html/GWTC-5.0/}{GWOSC}. The 5k columns use the first half of each 10k run; 5k times are interpolated, whereas 5k overlaps are computed directly. At 10,000 iterations, the last three columns give the largest within-run $\widehat R_{\rm loc}$, the minimum bulk effective sample size (ESS) $E_s$ among the five spin quantities averaged over the cold walkers at each iteration, and the outcome of the within-run checks. Parentheses identify the spin quantity with the lowest ESS.}\label{tab:runs}
\centering
\begin{tabular*}{.96\linewidth}{@{\extracolsep{\fill}}lrrrrrrrrrc@{}}
\toprule
&& \multicolumn{2}{c}{Time (min)} & \multicolumn{2}{c}{1D overlap (\%)} & \multicolumn{2}{c}{2D overlap (\%)}& & &\\
\cmidrule(lr){3-4}\cmidrule(lr){5-6}\cmidrule(lr){7-8}
Event& $\rho_{\rm net}$ & 5k & 10k & 5k & 10k & 5k & 10k & $\widehat R_{\rm loc}$ & $E_s$ & Within-run\\
\midrule
\eventrows
\bottomrule
\end{tabular*}
\end{widegridtable}
\twocolumngrid

\section{Event selection and reference posteriors}\label{sec:selection}
We selected the five events in Fig.~\ref{fig:post}(c) post hoc from completed analyses with archived configurations, irrespective of their convergence diagnostics (Table~\ref{tab:runs}). For each event we use the GWTC-5.0 posterior samples labeled \texttt{C00:IMRPhenomXPHM-SpinTaylor}. The catalog analysis used the same waveform family as ours and independently processed strain data. We refer to {\small GW240426\_031451, GW240920\_124024, GW241225\_082815, GW250114\_082203, and GW250118\_170523} by date.

\section{Timing and averaging}\label{sec:timing}
Table~\ref{tab:runs} lists the five primary runs, whose times sum to 113.1 min. Times to 5,000 iterations are interpolated between output timestamps, sum to 69.6 min, and differ from the times at 10,000 iterations by a median of 8.9 min per event.

\section{Overlap statistics and run sets}\label{sec:run-sets}
For each of the five events, we performed one primary run and three independent repeats. All 20 runs jointly sampled the source and calibration parameters. For each run, we compare 15 1D and 105 2D marginals with the same catalog sample for that event. We average the overlaps separately for 1D and 2D, giving equal weight to each projection and each run. At 5,000 iterations, the mean 1D/2D overlaps are 95.12/88.39\% for the five primary runs, 94.70/88.01\% for the 15 independent repeats, and 94.80/88.10\% for all 20 runs. At 10,000 iterations, the corresponding values are 95.96/90.08\%, 95.56/89.72\%, and 95.66/89.81\%. The 5,000-iteration window is the first half of each run. In all 20 runs, both the mean 1D overlap and the mean 2D overlap are higher at 10,000 iterations than at 5,000 iterations.

\pagebreak
\section{Within-run checks and between-run diagnostics}\label{sec:checks}
Within-run checks cover the six main observables of Table~\ref{tab:independent} and five spin quantities $a_1,a_2,\theta_1,\theta_2,h_1-h_2=a_1\cos\theta_1-a_2\cos\theta_2$; the sign of $h_1-h_2$ indicates the larger spin projection. For these diagnostics, we divide the 32 interacting cold walkers in each run into four groups of eight. For the same position in each of the four groups, we require the rank-normalized split $\widehat R\le1.03$ and a bulk ESS of at least 1000; the 16th, 50th, and 84th percentiles may shift by at most 0.5 standard deviations between halves.
Each of the five spin means must vary across iterations, have a finite Monte Carlo standard error, and reach bulk ESS $\ge100$. All within-run failures occurred here: among the five primary runs, only GW240426 passes all within-run checks (Table~\ref{tab:runs}).
For each observable, we average over the 32 interacting cold walkers at each iteration. The four independent starts yield four time series. From these we compute the rank-normalized split $\widehat R$ and its folded version, retain the larger, and evaluate bulk and tail ESS values. The between-run diagnostics in Table~\ref{tab:independent} use the same threshold, $\widehat R\le1.03$.

\onecolumngrid
\begin{widegridtable}
\caption{Between-run diagnostics for four independent initial states per event. Each row gives the largest between-run $\widehat R$ among the six observables at 5,000 and 10,000 iterations, the observable that attains this maximum at 10,000 iterations, the lowest bulk and tail effective sample sizes at 10,000 iterations, and the number of the four runs passing all within-run checks. Observables: detector-frame chirp mass $\Mc_{\rm det}$, mass ratio $q$, effective spin $\chi_{\rm eff}$, effective precession spin $\chi_p$, luminosity distance $D_L$, and cosine of the source inclination angle $\cos\theta_{JN}$; columns may refer to different observables.}\label{tab:independent}
\centering
\begin{tabular*}{\linewidth}{@{\extracolsep{\fill}}lrrrrrr@{}}
\toprule
Event &
Max $\widehat R$, 5k &
Max $\widehat R$, 10k &
10k observable &
Min bulk ESS &
Min tail ESS &
Runs passing\\
\midrule
\fourstartrows
\bottomrule
\end{tabular*}
\end{widegridtable}
\twocolumngrid

Four of the five events show a lower maximum between-run $\widehat R$ at 10,000 than at 5,000 iterations. At 10,000 iterations, 12 of 30 observable--event combinations are at or below 1.03, every event has at least one above 1.03, and 9 of 20 runs pass all within-run checks. For example, GW240426 has a maximum between-run $\widehat R$ of 1.0794 even though all four runs pass the within-run checks. Per-observable values are in the accompanying data tables.

For each event and each of the six main observables, we divide the range of the four posterior medians and the range of the four equal-tailed 90\% credible-interval widths by the median of the four interval widths. Across these 30 comparisons, the median relative range of the posterior median falls from 3.68\% at 5,000 iterations to 2.80\% at 10,000 iterations, and the median relative range of the width falls from 3.79\% to 3.11\%.

\section{Source-parameter and posterior-distribution comparison}\label{sec:parameters}
We use the archived 5th, 50th, and 95th percentiles of the GWPT-CUDA and catalog posteriors for 15 source parameters per event in the same coordinates and units. Periodic angles retain the same range and origin. The posterior median is the 50th percentile, and the interval width is the 95th minus the 5th percentile. For each parameter, we divide the absolute differences in posterior median and interval width between GWPT-CUDA and GWTC-5.0 by the corresponding catalog interval width. Across all 75 comparisons, the median normalized differences are 0.78\% and 1.12\%, respectively. Table~\ref{tab:parameters} summarizes per-event medians and the number of comparisons below 5\%; 66 of the 75 comparisons have both differences below 5\%.

\onecolumngrid
\begin{widegridtable}
\caption{Comparison of GWPT-CUDA and GWTC-5.0 for 15 source parameters per event at 10,000 iterations. Absolute differences in posterior median and interval width are expressed as percentages of the corresponding catalog 90\% credible interval width. We report the median normalized difference and the count below 5\% for each quantity, together with the count below 5\% for both. The final row summarizes all 75 comparisons.}\label{tab:parameters}
\centering
\begin{tabular*}{.88\linewidth}{@{\extracolsep{\fill}}lrrrrr@{}}
\toprule
Event & \multicolumn{2}{c}{Median normalized difference (\%)} & \multicolumn{3}{c}{Count below 5\%}\\
\cmidrule(lr){2-3}\cmidrule(lr){4-6}
 & Posterior median & Interval width & Posterior median & Interval width & Both\\
\midrule
\quantilerows
\bottomrule
\end{tabular*}
\end{widegridtable}
\twocolumngrid

\section{Posterior overlap}\label{sec:overlap}
We use 80 bins for each 1D marginal and a $32\times32$ grid for each pair, with bins spanning the catalog range or one angular period and including overflow bins. The 75 1D overlaps range from 92.03\% to 98.31\%, and the smallest of the 525 2D overlaps is 81.12\% (precession azimuth and reference phase, GW250118). For each of the six observables in Table~\ref{tab:independent}, we compute the 1-Wasserstein distance between the unbinned GWPT-CUDA and catalog samples, normalized by the standard deviation of the corresponding catalog posterior samples. Across the 30 event--observable pairs, the median is 0.037 and the maximum is 0.161, for $\chi_p$ of GW250114. We compare three ways of selecting 160,000 correlated samples per run. Across the five primary runs, the mean 2D overlaps are 88.39\% for the first half, 88.47\% for the second half, and 90.06\% for alternate iterations spanning the full run. The last value nearly matches the 90.08\% obtained with all 320,000 samples per run.

\section{Posterior contours}\label{sec:contours}
\postdisplaypenalty=10000
Figure~\ref{fig:post} uses $60\times60$ contour grids and each distance panel has its own scale. Mass and distance distributions use a one-bin Gaussian kernel; sky maps use the spherical kernel
\begin{equation*}
 K(\boldsymbol n,\boldsymbol n_j)\propto
 \exp\!\left[\frac{\boldsymbol n\cdot\boldsymbol n_j-1}{(4\pi/180)^2}\right].
\end{equation*}

\section{Branch probability}\label{sec:branches}
Branch probabilities are computed from unsmoothed counts on either side of $\theta_{JN}=90^\circ$. The median absolute difference in $P(\cos\theta_{JN}>0\mid d)$ between our posterior and GWTC-5.0 is 3.81 percentage points; the largest difference is for GW250114 (56.73\% versus 52.43\%), followed by GW240920 (54.45\% versus 58.44\%). At most 5 of the 320,000 physically allowed samples per event lie outside the distance--inclination grid.

\section{Calibration comparison for GW250114}\label{sec:calibration}
For GW250114, the primary run jointly sampled source and calibration parameters. In the fixed-calibration run, we held the calibration coefficients at their prior means. The two runs used the same initial state and random seed (661114016) and took 23.25 and 23.18~min, respectively. For each of the six main observables, the absolute difference between the posterior medians is less than 0.09 times the corresponding catalog posterior standard deviation. The posterior medians of luminosity distance are 403.73 and 404.44~Mpc, a difference of 0.71~Mpc. The four posterior medians from runs with joint sampling span 4.93~Mpc. Relative changes in the widths of the 90\% credible intervals (primary minus fixed, divided by the width in the fixed-calibration run) range from $-2.28\%$ to $+2.44\%$. We average each spin quantity over the cold walkers at each iteration and compute the bulk ESS of the resulting time series. The minimum bulk ESS $E_s$ is 13.5 in the primary run and 14.6 in the fixed-calibration run, both below the threshold of 100.

\end{document}